\documentclass[pdflatex,sn-mathphys-num]{sn-jnl}
\usepackage{setspace}
\usepackage{lineno}
\usepackage{graphicx}
\usepackage{booktabs}
\usepackage{placeins}
\usepackage{amsmath,amssymb,amsfonts}
\usepackage{tabularx}
\usepackage{array}
\usepackage{multirow}
\usepackage{tikz}

\begin{document}
\doublespacing
\title[Who Collaborates with Whom?]{Who Collaborates with Whom? Comparing Team Formation Across Collaborative Settings}

\author[1,2]{\fnm{Aubree} \sur{Xia}}\email{yxia7@nd.edu}

\author[1]{\fnm{Jiarui} \sur{Xia}}\email{jxia3@nd.edu}

\author[2]{\fnm{Noshir} \sur{Contractor}}\email{nosh@northwestern.edu}

\author*[1]{\fnm{Diego} \sur{Gómez-Zará}}\email{dgomezara@nd.edu}

\affil*[1]{\orgdiv{Department of Computer Science and Engineering}, \orgname{University of Notre Dame}, \orgaddress{\city{Notre Dame}, \state{Indiana}, \country{United States}}}

\affil[2]{\orgdiv{Department of Industrial Engineering and Management Sciences}, \orgname{Northwestern University}, \orgaddress{\city{Evanston}, \state{Illinois}, \country{United States}}}

\abstract{
Who collaborates with whom is a central question in team formation. Prior relationships, expertise, and status have been linked to collaboration, but most studies examine these factors within a single setting, making it difficult to determine whether the same associations recur across different forms of collective work. We analyze three datasets comprising 30 collaboration networks from classroom project teams, scientific co-authorship, and open-source software development. These settings differ in membership boundaries, time horizons, and opportunities for interaction. We use Exponential Random Graph Models (ERGMs) to estimate associations between prior collaboration, expertise, status, and observed collaboration ties, and random-effects meta-analysis to examine their consistency across networks. Prior collaboration showed the clearest recurring pattern: pairs with prior collaboration were more likely to collaborate during the focal period in all 30 networks, although the magnitude varied considerably. In contrast, associations involving expertise and status differed in direction and magnitude across networks. These findings distinguish a recurring association with prior collaboration from more variable expertise- and status-related associations, offering a comparative perspective on team formation across organizational settings.}


\maketitle

\section{Introduction}
Forming collaborative teams is central to organizational work and collective action. People often consider potential collaborators' expertise, experience, and status, but existing social relationships and network structures also shape who ultimately works together \cite{hinds2000choosing,contractor2013some,twyman2022teammate}. Who joins a team can shape the knowledge available to its members, how easily they coordinate, and how effectively they work together \cite{reagans2004make}. Therefore, understanding team assembly can help explain how teams and collaboration networks emerge and inform efforts to support effective team formation.

Research on team formation has identified several mechanisms that can shape who works together. For instance, prior collaboration can reduce uncertainty about a potential partner and provide information about that person's expertise, reliability, and work practices \cite{hinds2000choosing,Granovetter1985,Gulati1995,ReagansArgoteBrooks2005}. Expertise and experience may make some people more attractive as collaborators, while status characteristics---such as prominence, recognition, or prior leadership within a community---can shape access to collaboration opportunities and partner selection \cite{chen2012introduction,torlo2017network,lungeanu2014understanding}. Similarity may also influence collaborator choice because people often find it easier to communicate and coordinate with others who resemble them on relevant characteristics \cite{RiveraSoderstromUzzi2010,McPherson2001}. At the same time, teams may benefit from bringing together people with different levels of expertise and status, creating a tension between similarity and disparity in team assembly \cite{hinds2000choosing,reagans2004make}. 

Despite substantial research on these assembly mechanisms, much of the evidence comes from studies of team formation within individual collaborative settings. For example, research on student teams has examined how individual characteristics and social-network information shape teammate preferences and eventual team composition \cite{GomezZara2019,GomezZara2020}. Studies of scientific collaboration have linked prior co-authorship, complementarity, and domain expertise to subsequent collaboration \cite{DahlanderMcFarland2013,DeStefanoEtAl2021,lungeanu2014understanding}. Research on open-source software development has similarly examined the roles of prior relationships and developer characteristics in project participation \cite{HahnMoonZhang2008,Casalnuovo2015}. Although team-assembly processes can leave identifiable patterns in collaboration networks \cite{GuimeraEtAl2005}, it remains unclear whether the same relational and individual characteristics play similar roles in team formation across organizational settings, or whether their importance varies with the way collective work is organized. For example, the relative importance of expertise and prior collaboration may differ between open-source projects, where contributors might prioritize demonstrated technical expertise, and scientific collaborations, where researchers might favor previous collaborators when starting new projects. Comparing observed collaboration ties across multiple settings can help establish whether prior relationships, expertise, and status exhibit similar patterns. Therefore, we ask the following four research questions:

\begin{itemize}
    \item \textbf{RQ1:} How consistently does prior collaboration relate to team formation across organizational settings?
    \item \textbf{RQ2:} How consistently do expertise and differences in expertise relate to team formation across these settings?
    \item \textbf{RQ3:} How consistently do status and differences in status relate to team formation across these settings?
    \item \textbf{RQ4:} How does the distribution of collaboration ties among individuals vary across organizational settings?
\end{itemize}

We address these questions by jointly analyzing collaboration networks from three organizational settings: classroom project teams, scientific co-authorship, and open-source software development. We selected these settings because they all involve decisions about whom to work with or which collaborative projects to join, but differ in how these choices are structured \cite{hinds2000choosing,GomezZara2019}. Classroom teams form within bounded groups, scientific collaborations develop around research projects and publications, and open-source developers contribute to distributed software repositories \cite{SchurmannEtAl2024,hall2018,DabbishEtAl2012,HahnMoonZhang2008}. Comparing these settings allows us to examine whether theoretically motivated associations recur across different forms of collective work.

Our analysis draws on three datasets comprising 30 collaboration networks: 10 \textit{MyDreamTeam} (MDT) classroom project-team networks \cite{GomezZara2019}, 10 journal-specific co-authorship networks derived from SciSciNet \cite{lin2023}, and 10 programming-language co-contribution networks constructed from GHTorrent \cite{Gousios2013}. Including multiple networks within each setting allows us to assess whether the observed patterns extend beyond individual classrooms, journals, or programming communities. Across these datasets, we represent collaboration ties as shared team membership, repository co-contribution, or coauthorship. They capture observed collaborative participation rather than the decisions that led individuals to work together. 

By combining these collaboration networks, we examine whether prior relationships, expertise, and status---which previous research has identified as important considerations in team assembly \cite{hinds2000choosing,chen2012introduction,torlo2017network}--- are associated with the emergence of collaboration ties. We operationalize these mechanisms using measures appropriate to each setting and investigate whether these associations recur across different forms of collaborative work.

We organize our analysis using the Multi-Theoretical Multi-Level (MTML) framework, which explains network formation through mechanisms operating at different levels of analysis \cite{contractor2006testing}. In our study, expertise and status represent actor-level characteristics, prior collaboration and differences in these characteristics capture dyadic mechanisms, and the distribution of collaboration ties reflects structural constraints. We examine these mechanisms using Exponential Random Graph Models (ERGMs) \cite{RobinsEtAl2007}, which allow us to simultaneously test hypotheses about how individual attributes, dyadic relationships, and network structure are associated with observed collaboration ties. We estimate a block-diagonal ERGM across all 30 networks to jointly test our team formation hypotheses. We also use setting-specific and separate-network ERGMs, complemented by random-effects meta-analysis, to examine variation among networks within each setting \cite{duxburyWertsching2023}. Because the data are observational, we interpret the estimates as associations rather than causal effects \cite{StephensCummings2021,shalizi2011,EgamiTchetgenTchetgen2024}.

Using this comparative framework, we find that prior collaboration is positively associated with subsequent collaboration in all 30 networks, making relational history the clearest pattern shared across the three organizational settings, although the magnitude of this relationship varies considerably. Expertise and status show more differentiated results. Higher expertise is generally associated with fewer collaboration ties in classroom and scientific networks, whereas its relationship with collaboration varies in direction across software communities. Differences in status also tend to be smaller among collaborators in software and scientific networks, but this pattern is not evident in classroom teams. These findings show that the mechanisms associated with team formation differ in their consistency across organizational settings: some exhibit recurring associations with collaboration, while others vary substantially in direction and magnitude across networks.

The remainder of the paper presents our hypotheses for examining team assembly processes, describes the three datasets and the modeling approach, reports results across the collaboration networks, and discusses their implications for understanding team assembly across settings.

\section{Hypothesis development}
\label{sec:hypotheses}

To examine the factors that explain team assembly, we build our hypotheses on theories of the formation of social networks \cite{contractor2006testing,hinds2000choosing} and research on groups and teams \cite{levine1998small,hackman2010group}. We study how individual-, relational-, and structural-level factors are associated with the formation of collaborative teams.

\subsection{Prior collaboration}

Prior collaboration increases the likelihood of future collaboration through two related mechanisms: reducing uncertainty about potential collaborators and facilitating access to future collaboration opportunities \cite{cummings2008collaborates,GomezZara2019}. The first mechanism operates through the information individuals acquire when working together. Previous collaborations provide firsthand knowledge of a colleague's expertise, reliability, and ability to contribute to collective work, which is difficult to assess through reputation or credentials alone \cite{ReagansArgoteBrooks2005}. This information reduces uncertainty about potential collaborators and provides a basis for evaluating future partnerships. Hinds et al.~\cite{hinds2000choosing} examined this process among students who initially worked in assigned groups and subsequently chose their own teammates. Students were more likely to select colleagues with whom they had established positive working relationships. 

Beyond reducing uncertainty, previous collaborations facilitate access to future opportunities for collaboration. Existing professional relationships influence how individuals learn about new projects and connect with potential collaborators. In open-source software development, Hahn et al.~\cite{HahnMoonZhang2008} found that developers were more likely to join projects initiated by individuals with whom they had strong prior collaboration ties. Similarly, longitudinal research on scientific coauthorship shows that researchers who have published together are more likely to collaborate on subsequent publications~\cite{lerner2025relational}. Ramasco and Morris~\cite{Ramasco2006} describe this tendency to maintain established partnerships as \emph{social inertia}, reflecting the persistence of collaborative relationships over time. 

Although new projects create opportunities to establish relationships with unfamiliar collaborators, existing ties continue to influence the development of collaboration networks. Therefore, information acquired through previous partnerships and opportunities afforded by established relationships support the expectation that prior collaboration is positively associated with subsequent collaboration. We posit:

\begin{quote}
    \textit{\textbf{H1 (Prior collaboration).} Individuals who have collaborated previously are more likely to collaborate during the focal period.}
\end{quote}

\subsection{Expertise and competence}

Expertise increases an individual's opportunities for collaboration by providing knowledge and capabilities that contribute to collective work~\cite{bozeman2004scientists,bailey2017social}. Individuals with greater expertise can address specialized problems, evaluate alternative solutions, and contribute to tasks that require advanced knowledge or experience. These capabilities are valuable to potential collaborators who lack the resources needed to accomplish particular objectives~\cite{birnholtz2007researchers}. Moreover, expertise extends the range of projects to which an individual can contribute, creating opportunities to establish collaborative relationships with different partners.

Information about competence influences how individuals evaluate prospective collaborators. In an experiment with university students, Ülker and Bodemer \cite{ulker2025selecting} found that potential learning partners described as more competent received higher selection ratings, even when participants had to recall information about their competence from memory. Examining teammate invitation networks, Twyman et al. \cite{twyman2022teammate} found that participants with greater competence sent more invitations to potential teammates across two independent samples. Together, these findings suggest that expertise influences both how individuals evaluate potential collaborators and how actively they seek opportunities to collaborate. We therefore posit:

\begin{quote}
    \textit{\textbf{H2 (Expertise).} Individuals with greater expertise are expected to participate in more collaboration ties.}
\end{quote}

\subsection{Expertise disparity}

Differences in expertise can create opportunities for collaboration when individuals contribute at different levels of proficiency. Projects often involve tasks that require advanced knowledge alongside work that less-experienced contributors can undertake with guidance. For instance, in open-source software communities, experienced contributors help newcomers understand unfamiliar code, identify suitable tasks, and develop technical skills \cite{steinmacher2021being}. Moreover, scientific teams that incorporate new members are associated with more original and multidisciplinary research \cite{zeng2021fresh}. These differences allow collaborators to contribute to the same project according to their capabilities.

Unequal expertise also gives individuals different reasons to establish a collaborative relationship. Less-experienced individuals gain access to knowledge and opportunities to undertake more demanding work, while experienced individuals gain assistance with project execution and opportunities to mentor developing colleagues. Bozeman and Corley~\cite{bozeman2004scientists} identify mentoring as a collaboration strategy among established scientists, indicating that supporting junior colleagues can itself be a reason to collaborate. In professional pair-programming sessions, Plonka et al.~\cite{plonka2015knowledge} documented how experienced developers helped less-experienced partners participate in shared tasks through instructions, suggestions, and other forms of guidance. Although differences in technical understanding introduce coordination costs, both collaborators stand to benefit from the relationship even when their contributions are unequal. These distinct but compatible benefits provide a reason for collaboration ties to form across expertise levels.

At a given level of combined expertise, pairs with unequal proficiency exhibit a different distribution of capabilities than pairs with similar expertise. One highly experienced collaborator can address demanding problems, while a less-experienced partner contributes to other tasks and develops new competencies. When projects require contributions at varying levels of complexity, this arrangement creates opportunities less readily available to pairs with comparable expertise. We therefore expect greater differences in expertise to be associated with a higher likelihood of collaboration. Our third hypothesis is:

\begin{quote}
    \textit{\textbf{H3 (Expertise disparity)}. At a given combined expertise level, individuals with greater differences in expertise are more likely to collaborate.}
\end{quote}

\subsection{Status and collaboration}

Status reflects the recognition individuals receive within a professional or organizational community and shapes how others evaluate the value of an association \cite{piazza2014status}. Working with a highly recognized individual can increase a project's visibility and connect collaborators with professional audiences, resources, and opportunities beyond their existing networks. These benefits arise from the individual's social standing rather than solely from the expertise they contribute. High-status individuals are also visible to a broader pool of potential collaborators. Their recognition increases the likelihood that others become aware of their work, while the benefits of affiliation give those individuals reasons to establish collaborative relationships.

High status creates opportunities for collaboration because more prospective partners stand to benefit from an affiliation with a recognized individual. For instance, early-career researchers who coauthored with highly cited scientists subsequently are likely to experience greater career success than comparable researchers without such collaborations \cite{li2019early}. Turning these opportunities into collaboration ties also requires access to the recognized individual and a project to which both partners can contribute. For instance, Rua-Gomez et al. \cite{rua2023reaching} found that geographic and network proximity shaped collaboration ties with famous scientists in pharmaceutical research laboratories. Therefore, higher status can expand the pool of potentially valuable relationships, while existing connections and opportunities for joint work influence which ties become established. We expect higher-status individuals to participate in more collaboration ties than low-status individuals. Our fourth hypothesis is: 

\begin{quote}
    \textit{\textbf{H4 (Status)}. Individuals with higher status are expected to participate in more collaboration ties.}
\end{quote}

\subsection{Status disparity}
Status differences can support collaboration by exchanging professional recognition for project contributions. Lower-status individuals gain visibility and access to established networks through their association with more recognized collaborators. Higher-status individuals, in turn, benefit from the effort and resources provided by partners who value that affiliation. Research on status-asymmetric relationships shows that higher-status actors can obtain greater effort from lower-status partners as the difference in their standing increases \cite{castellucci2010s}. Consequently, the status gap influences what each individual stands to gain from the relationship: greater differences can increase the value of affiliation for one partner and the contributions available to the other.

Status differences can also discourage partnership formation. Bhattacharya and Dugar \cite{bhattacharya2014partnership} experimentally found that collaboration became less likely as the social-status gap between potential partners increased. However, these barriers may be overcome when both partners expect sufficient benefits from the relationship. In the venture capital industry, Zhelyazkov and Tatarynowicz \cite{zhelyazkov2021marriage} found that lower-status firms were more successful in attracting higher-status partners when they offered promising investment opportunities. Their findings suggest that the benefits of a shared project can make collaboration attractive despite differences in professional standing.

In project-based collaboration, we expect opportunities to exchange professional recognition for valuable contributions to favor relationships between individuals with unequal status, even after accounting for their combined status. Our fifth hypothesis is:

\begin{quote}
    \textit{\textbf{H5 (Status disparity)}. At a given combined status level, individuals with larger status differences are more likely to collaborate.}
\end{quote}

\subsection{Structural constraints on collaboration}
Collaboration requires time and attention, limiting the number of relationships individuals can maintain. At the network level, these individual constraints may influence how collaboration ties are distributed. Although highly connected individuals may have greater opportunities to attract additional collaborators, their existing relationships also require time and attention, potentially limiting their capacity to establish new ties. Network models have shown that the costs of adding connections can limit the growth of highly connected nodes \cite{amaral2000classes}. Research on collaboration networks has similarly identified finite periods of activity as constraints on tie accumulation \cite{ramasco2004self}. More recently, Lee and Li \cite{lee2026activity} demonstrated how activity constraints can limit the growth of highly connected nodes, with corresponding patterns of degree saturation in scientific and music collaboration networks. Together, these studies suggest that individual constraints on collaborative capacity may limit the concentration of ties among highly connected individuals. Our sixth and final hypothesis is:
\begin{quote}
    \textit{\textbf{H6 (Degree distribution)}. Collaboration ties are expected to be more evenly distributed across individuals.}
\end{quote}

\section{Data}
\label{sec:data}

We tested our hypotheses across three empirical settings: classroom project teams formed through MyDreamTeam (MDT), open-source software development observed through GHTorrent, and scientific co-authorship represented in SciSciNet. From each data source, we selected ten networks—course sessions, programming-language communities, and journals, respectively—to examine variation within each setting while maintaining an equal number of networks across them. These networks were intended to capture different instances of each form of collaboration rather than constitute statistically representative samples of their broader populations. Table~\ref{tab:data_overview} summarizes how collaboration, prior relationships, expertise, and status characteristics are represented in each setting.

\begin{table}[t]
\centering
\caption{Overview of the three data sources and the measures used to construct the collaboration networks.}
\label{tab:data_overview}

\footnotesize
\setlength{\tabcolsep}{3pt}
\renewcommand{\arraystretch}{1.4}

\begin{tabularx}{\textwidth}{
    @{}
    >{\raggedright\arraybackslash}p{2 cm}
    >{\raggedright\arraybackslash}p{1.85cm}
    *{5}{>{\raggedright\arraybackslash}X}
    @{}
}
\toprule
\textbf{Network} &
\textbf{Data source} &
\textbf{Data level} &
\textbf{Collab. tie} &
\textbf{Prior collaboration} &
\textbf{Expertise} &
\textbf{Status characteristic} \\
\midrule

Classroom project-team networks &
MyDreamTeam & 
Course sessions &
Same project team &
Prior work relationship &
Project-relevant skills &
Leadership experience \\

Software co-contribution networks &
GHTorrent &
Programming languages &
Same qualifying repository &
Earlier co-contribution &
Prior repository participation &
Follower count \\

Scientific co-authorship networks &
SciSciNet &
Published in a journal & 
Co-authorship &
Prior co-authorship &
Prior publication activity &
$h$-index \\

\bottomrule
\end{tabularx}
\end{table}

The three data sources differ substantially in scale and participation. In the two large archival datasets, GHTorrent and SciSciNet, we applied activity thresholds to focus the analysis on actors with sustained involvement in the focal setting and reduce network sparsity. These thresholds, along with the selected databases and observation periods, define the scope of the present analysis rather than the requirements of the MTML framework. The same comparative modeling procedure could be applied to networks constructed using alternative datasets, observation periods, or activity thresholds. The distributions of these thresholds across the datasets are reported in Additional file 6. Table~\ref{tab:data_descriptives} summarizes the resulting networks after applying the selection procedures described below. Complete network-level characteristics are reported in Additional file 1.

\begin{table}[htbp]
\centering
\caption{Descriptive statistics for the analyzed collaboration networks.}
\label{tab:data_descriptives}

\footnotesize
\setlength{\tabcolsep}{3pt}
\renewcommand{\arraystretch}{1.1}

\begin{tabularx}{\textwidth}{
    @{}
    >{\raggedright\arraybackslash}p{3.0cm}
    >{\centering\arraybackslash}X
    >{\centering\arraybackslash}X
    >{\centering\arraybackslash}X
    >{\centering\arraybackslash}X
    >{\centering\arraybackslash}X
    @{}
}
\toprule
\textbf{Data source (networks)} &
\textbf{Nodes} &
\textbf{Edges} &
\textbf{Density} &
\textbf{Prior dyads} &
\textbf{Prior density} \\
\midrule

Classroom networks (10) &
553 (39--96) &
1,037 (43--178) &
6.4\% (3.5--10.7\%) &
1,834 &
11.3\% \\

Software co-contribution networks (10) &
2,582 (29--522) &
16,447 (76--5,272) &
3.7\% (0.9--29.2\%) &
47,280 &
10.6\% \\

Scientific co-authorship networks (10) &
4,049 (71--920) &
42,192 (107--24,871) &
3.2\% (0.66--6.40\%) &
13,057 &
1.0\% \\

\midrule
All networks (30) &
7,184 &
59,676 &
3.3\% &
62,171 &
3.5\% \\

\bottomrule
\end{tabularx}

\vspace{3pt}
\begin{minipage}{\textwidth}
\footnotesize
\textit{Note.} Values in parentheses report the range across the ten individual networks within each data source. Nodes are summed across constituent networks and therefore should not be interpreted as unique individuals across networks. All networks are undirected and non-weighted. Edges denote focal-period collaboration ties, and prior dyads denote previously observed collaboration relationships. Density and prior density use the sum of possible within-network dyads, $\sum_j n_j(n_j-1)/2$; dyads belonging to different sessions, programming-language communities, or journals are not treated as possible ties.
\end{minipage}
\end{table}

\subsection{MyDreamTeam Dataset}

We used data collected through MyDreamTeam (MDT), a web-based platform designed to support participants in forming project teams \cite{GomezZara2020}. In MDT sessions, participants created profiles, reported information about their skills and existing relationships before forming their project teams. After creating their profiles, participants searched for potential teammates and sent invitations to form teams. The resulting data captured both the teams that were ultimately formed and information about participants and their prior relationships. For this study, we selected ten course sessions---five undergraduate and five graduate sessions---and constructed one collaboration network for each session.

The MDT data were collected under Northwestern University Institutional Review Board protocol \#STU00078513. Participants provided electronic consent for their data to be used for research, and identifiers were removed before analysis. Because the individual-level records remain subject to the applicable IRB and data-use restrictions, the full MDT dataset is not publicly available \cite{GomezZara2026}.

\paragraph{Nodes.}
Within each session, nodes represent individual participants, with each participant appearing in only one selected session. The ten selected sessions contained 553 participants (range: 39--96 per session). All participants had complete information for the expertise and status measures, and none was an isolate in the focal collaboration networks. Consequently, no participants were excluded during analytic filtering.

\paragraph{Edges.}
An undirected binary edge connects two participants when they belonged to the same project team. The final ten networks contained 1,037 observed current-team ties (range: 43--178 ties per session).

\paragraph{Prior collaboration.}
Prior collaboration was coded as 1 when two participants reported a pre-existing work relationship on the platform, and 0 otherwise. We treated these relationships
as undirected and collapsed repeated records into a single prior-collaboration indicator. Across the 16,262 possible within-session dyads, 1,834 (11.28\%)
were prior-collaboration dyads. Of the 1,037 observed current-team ties, 336 (32.40\%) also had a reported prior-collaboration relationship.

\paragraph{Expertise.}
We operationalized expertise using participants' self-reported competence on skills relevant to the focal project \cite{GomezZara2019}. Participants rated
six skills selected for the project, including technical, communication, and research-related competencies, on a five-point scale ranging from ``not at all
skilled'' to ``extremely skilled.'' Undergraduate sessions used a common set of technical and communication skills, whereas graduate sessions adapted their
skills to the course project. We calculated each participant's expertise score as the arithmetic mean of the available skill ratings. Raw scores were
relatively concentrated ($M=3.24$, $SD=0.52$; median $=3.26$, IQR $=[2.93,3.57]$). For model estimation, scores were standardized within each session.

\paragraph{Status characteristic.}
The status measure captures prior leadership experience rather than formal authority within the focal team. The participant profile included a modified version of the Adolescent Leadership Activities Scale \cite{Mumford1993}, with eight items describing leadership experiences in school, college, and other organizations. Participants rated each item on a five-point scale, and we calculated the leadership-experience score as the arithmetic mean of the available responses. Raw scores were similarly bounded ($M=3.88$, $SD=0.73$; median $=4.00$, IQR $=[3.38,4.40]$). For model estimation, scores were standardized within each session. Full session-specific raw distributions are reported in Additional file 1.

\subsection{GHTorrent Dataset}

GHTorrent is an offline mirror of publicly available GitHub data collected through the GitHub API, stored in relational and raw-data databases, and distributed as database dumps \cite{Gousios2013}. We selected the ten most common repository languages in GHTorrent, ranked by the number of repositories: C, C++, CSS, HTML, Java, JavaScript, Jupyter Notebook, Python, Ruby, and TypeScript. For each language, we constructed a co-contribution network using repository, user, and commit records. We used follower relationships separately to measure status. We used the GHTorrent database snapshot dated 6 March 2021.

The focal collaboration period was April 2020. Measures of prior collaboration and expertise were constructed from activities recorded before 1 April 2020. Follower counts were obtained from the March 2021 GHTorrent snapshot and are therefore treated as a snapshot-based indicator of status or visibility rather than as a strictly pre-period measure.

GHTorrent is publicly available for research use. For non-commercial purposes, including academic research, the dataset is distributed under the Creative Commons Attribution-ShareAlike 4.0 license.

\paragraph{Nodes.}
We selected repositories created in April 2020 whose primary language matched one of the ten study categories. For each repository, we counted each author's cumulative commits recorded in the March 2021 GHTorrent snapshot, including contributions made after April 2020.

We retained author--repository pairs with at least 10 commits to identify sustained repository-level participation. For each author, we then counted the number of repositories satisfying this criterion. Within each language, we retained authors at or above the nearest-rank 99th percentile of this distribution, including ties at the cutoff. This procedure yielded 5,191 language-specific author records.

After constructing the collaboration networks, we excluded 2,609 isolates (50.3\%), leaving 2,582 nodes across the ten networks. Additional file~6 provides the distributions and comparisons with alternative thresholds supporting these selection criteria.

\paragraph{Edges.}
Unlike the cumulative commit counts used to select nodes, collaboration ties were defined using activity during April 2020. Within each language-specific network, an undirected edge connects two users when both made at least 10 commits to the same repository during that month. When two users contributed to multiple qualifying repositories, these contributions were represented by a single binary collaboration tie.

\paragraph{Prior collaboration.}
We classified two users as having prior collaboration if both had made at least one commit to the same repository in the focal language before 1 April 2020. This measure was binary, regardless of how many repositories they had previously shared. Across the ten language-specific networks, 47,280 of the 446,409 possible dyads (10.59\%) had prior collaboration. Among the 16,447 observed focal ties, 14,767 (89.79\%) connected users with prior collaboration.

\paragraph{Expertise.}
We operationalized expertise as the number of distinct repositories in the focal programming language to which a developer had made at least one commit before 1 April 2020. This individual-level measure captures the breadth of a developer's contribution experience rather than their history of collaboration with particular partners. Raw expertise was highly right-skewed ($M=790.60$, $SD=13,502.42$; median $=24$, IQR $=[5,117.75]$); 193 developers (7.47\%) had a value of zero. For model estimation, this count was transformed using $\log(1+x)$ and standardized within each programming-language network.

\paragraph{Status.}
We used each developer's GitHub follower count in the March 2021 GHTorrent snapshot as an indicator of status or visibility within the platform. Follower counts were highly right-skewed ($M=307.45$, $SD=2,792.20$; median $=1$, IQR $=[0,33]$), with 1,285 developers (49.77\%) having no followers. For model estimation, we applied $\log(1+x)$ to follower counts and standardized the transformed values within each programming-language network. Full raw distributions are reported in Additional file~1.

\subsection{SciSciNet Dataset}

We used SciSciNet v1, a large-scale open data resource for science-of-science research \cite{lin2023}. It is publicly distributed via Figshare, and the data files used in this study are released under the CC0 public-domain dedication. We used the publication, journal, paper--author-affiliation, and author-level records to construct journal-specific co-authorship networks and measures of prior collaboration, expertise, and scholarly status. 

We selected ten journals spanning multiple disciplinary areas: \textit{Cell}, \textit{Ecological Applications}, \textit{Geology}, \textit{Journal of the ACM}, \textit{Nature Climate Change}, \textit{Nature Materials}, \textit{Organization Science}, \textit{Psychological Science}, \textit{The Economic Journal}, and \textit{The New England Journal of Medicine}. The journals provide variation in disciplinary context and collaboration practices while maintaining the same number of networks used in the other two settings. This purposive selection is not intended to be statistically representative of the broader population of scientific journals.

\paragraph{Nodes.}
We selected 2020 as the focal observation period because it was the last complete calendar year before the December 2021 snapshot underlying SciSciNet v1. For each journal, we identified authors who published at least one paper during 2020 and counted their publications in that journal. We used the journal-specific 95th percentile of these counts as the inclusion threshold (nearest-rank method), retaining all authors who met or exceeded this value. The threshold was one paper in five journals, where all eligible authors were retained, and two papers in the remaining five journals, where 5.11\%--13.90\% of eligible authors were retained.

Across the ten journals, 4,220 author--journal records met this criterion. Of these, 171 (4.1\%) were isolates with no coauthorship ties to other retained authors during 2020. We excluded these isolates before model estimation, leaving 4,049 nodes and 42,192 coauthorship ties across the ten journal-specific networks. Additional file~6 (Table~S12 and Figures~S67--S76) reports the publication-count distributions and comparisons with alternative selection thresholds.

\paragraph{Edges.}
An undirected edge connects two retained authors when they co-authored at least one paper in the focal journal during 2020. Multiple papers co-authored by the same pair during the focal period were collapsed into a single co-authorship tie.

\paragraph{Prior collaboration.}
Prior collaboration was coded as 1 if two authors had co-authored at least one paper in the same target journal before 2020, and as 0 otherwise. Multiple previously co-authored papers were collapsed into a single prior co-authorship indicator. Among the 42,192 coauthorship ties observed in 2020, 12,387 (29.36\%) connected authors who had collaborated previously.

\paragraph{Expertise.}
We operationalized expertise using an author's publication experience in the focal journal, measured by the number of distinct papers published there before 2020. Publication counts were right-skewed ($M=1.73$, $SD=4.60$; median $=0$, IQR $=[0,2]$), with 2,369 authors--journal records (58.51\%) having no such publications. For model estimation, we transformed the counts using $\log(1+x)$ and standardized them within each journal-specific network.

\paragraph{Status.}
We measured scholarly status using each author's $h$-index reported in SciSciNet. Because SciSciNet v1 is based on the December 2021 release of Microsoft Academic Graph, these values may include publications and citations from after 2020. We therefore interpret the $h$-index as a snapshot-based indicator of scholarly status. Authors without a reported $h$-index were assigned a value of zero. Raw $h$-index values had $M=26.16$, $SD=28.52$, median $=16$, and IQR $=[6,36]$; 89 authors (2.20\%) had a value of zero. For model estimation, the $h$-index was transformed using $\log(1+x)$ and standardized within each journal-specific network. Full raw distributions are reported in Additional file 1.

\section{Methods}
\label{sec:methods}

\subsection{ERGM specification}
\label{sec:ergm-specification}

We examined the collaboration networks using Exponential Random Graph Models (ERGMs), which estimate the probability of observing a particular network configuration among the possible configurations for a given set of nodes \cite{RobinsEtAl2007}. ERGMs can simultaneously model individual characteristics, relationships between pairs of actors, and structural patterns in the network as a whole. Unlike approaches that treat each potential tie as an independent observation, ERGMs can account for dependencies among ties through structural terms. Their coefficients describe associations between network characteristics and the conditional likelihood of a tie, accounting for the other terms in the model.

To test H1--H6 across the three organizational settings, we estimated a pooled block-diagonal ERGM combining 30 undirected collaboration networks. These included 10 classroom project-team networks, 10 programming-language co-contribution networks, and 10 journal-specific coauthorship networks. The combined ERGM estimates a common coefficient for each model term across all 30 networks while preserving their individual boundaries. Each network occupied a separate block along the diagonal of the combined adjacency matrix, with ties representing observed collaboration during its focal period \cite{tolochko2024same}. The corresponding actor characteristics and prior-collaboration relationships are aligned with each block. Dyads connecting actors from different networks are treated as structural zeros, meaning that they are excluded from the set of possible collaboration ties rather than counted as instances of non-collaboration \cite{krivitsky2023ergm}. We implemented this restriction using the \texttt{blockdiag(block\_id)} constraint from \textit{statnet}. 

To examine whether these associations differ across organizational settings, we also estimated three setting-specific block-diagonal ERGMs. Each model combined the ten networks from one setting: classroom project teams, software co-contribution, or scientific coauthorship. These models used the same seven terms, fixed degree-decay parameter, and structural-zero constraints as the combined model, but estimated separate coefficients for each setting.

Because the networks differ in size and tie prevalence, the combined coefficients should not be interpreted as equally weighted averages of the network-specific associations. Pooled ERGM estimates may also be sensitive to differences in unexplained variation across networks \cite{duxburyWertsching2023}. We therefore interpret the combined estimates alongside the setting-specific models and the separate-network analyses described in Section~\ref{sec:separate-ergms}.

\subsection{ERGM terms and hypotheses}
\label{sec:ergm-terms}

We specified seven ERGM terms to examine the six hypotheses (Table~\ref{tab:ergm-terms}). The \texttt{edges} term accounts for the baseline prevalence of collaboration ties. Prior collaboration (H1) captures the association between previous collaborative relationships and collaboration during the focal period (\texttt{edgecov(prior)}). It was defined within the boundaries of each dataset, as described in Section~\ref{sec:data}. Expertise (H2) and status (H4) capture whether individuals with higher levels of these characteristics participate in more collaboration ties. Because the networks are undirected, these measures incorporate the characteristics of both actors in each relationship (\texttt{nodecov(expertise)} and \texttt{nodecov(status)}).

Expertise disparity (H3) and status disparity (H5) examine whether differences in these characteristics are associated with observed collaboration ties. We operationalize disparity as the absolute difference in expertise or status between two potential collaborators. By including the corresponding actor-level terms, we account for their combined expertise or status when examining these differences. Positive coefficients indicate that individuals with greater differences are more likely to collaborate. Negative coefficients indicate a tendency toward similarity. We represent these relationships using \texttt{absdiff(expertise)} and \texttt{absdiff(status)}.

Finally, degree distribution (H6) captures how collaboration ties are distributed across individuals in the network. A more even distribution indicates that ties are spread across a broader set of individuals, whereas a concentrated distribution indicates that a smaller number of individuals account for more relationships. We represent this structural pattern using the geometrically weighted degree term, with its decay parameter fixed at 0.50 (\texttt{gwdegree(0.50, fixed=TRUE)}). Positive coefficients favor a more even distribution of ties, whereas negative coefficients favor greater concentration. Because this term is nonlinear, its coefficient does not have a constant dyadic odds-ratio interpretation \cite{hunter2007curved}.


\newcommand{\ergmpairpic}[2]{%
\begin{tikzpicture}[baseline=-0.5ex,
every node/.style={circle,draw,minimum size=6mm,inner sep=1pt,font=\scriptsize}]
\node (a) at (0,0) {#1};
\node (b) at (1.55,0) {#2};
\draw[thick] (a)--(b);
\end{tikzpicture}%
}

\newcommand{\ergmpriorpic}{%
\begin{tikzpicture}[baseline=-0.5ex,
every node/.style={circle,draw,minimum size=5mm,inner sep=0pt}]
\node (a) at (0,0) {};
\node (b) at (1.55,0) {};
\draw[thick] ([yshift=2pt]a.east)--([yshift=2pt]b.west);
\draw[densely dashed,gray] ([yshift=-2pt]a.east)--([yshift=-2pt]b.west);
\end{tikzpicture}%
}

\newcommand{\ergmdegreepic}{%
\begin{tikzpicture}[baseline=-0.5ex,
every node/.style={circle,draw,minimum size=4mm,inner sep=0pt}]
\node (a) at (0,0) {};
\node (b) at (0.85,0.52) {};
\node (c) at (0.85,0) {};
\node (d) at (0.85,-0.52) {};
\draw[thick] (a)--(b) (a)--(c) (a)--(d);
\end{tikzpicture}%
}

\begin{table}[htbp]
\centering
\small
\caption{Constructs and ERGM terms included in the full specification and their corresponding hypotheses. Solid lines represent focal-period collaboration ties, while the dashed line represents prior collaboration. Upward and downward arrows indicate relatively high and low expertise ($E$) or status ($S$). The diagrams illustrate the terms without implying an expected coefficient sign.}
\label{tab:ergm-terms}

\renewcommand{\arraystretch}{1.3}

\begin{tabularx}{\textwidth}{@{}p{0.3\textwidth}p{0.19\textwidth}p{0.07\textwidth}X@{}}
\toprule

\textbf{Construct}\newline
\textbf{(ERGM term)} &
\textbf{Schematic} &
\textbf{Hyp.} &
\textbf{Interpretation} \\

\midrule

Baseline tie prevalence\newline
(\texttt{edges}) &
\ergmpairpic{}{} &
--- &
Baseline prevalence of collaboration ties. \\

Prior collaboration\newline
(\texttt{edgecov(prior)}) &
\ergmpriorpic &
H1 &
Association between prior collaboration and focal-period collaboration. \\

Expertise\newline
(\texttt{nodecov(expertise)}) &
\ergmpairpic{$E$}{$E^\uparrow$} &
H2 &
Association between actors' expertise and their number of collaboration ties. \\

Expertise disparity\newline
(\texttt{absdiff(expertise)}) &
\ergmpairpic{$E^\uparrow$}{$E^\downarrow$} &
H3 &
Association between differences in expertise and collaboration; positive coefficients indicate greater dissimilarity. \\

Status\newline
(\texttt{nodecov(status)}) &
\ergmpairpic{$S$}{$S^\uparrow$} &
H4 &
Association between actors' status and their number of collaboration ties. \\

Status disparity\newline
(\texttt{absdiff(status)}) &
\ergmpairpic{$S^\uparrow$}{$S^\downarrow$} &
H5 &
Association between differences in status and collaboration; positive coefficients indicate greater dissimilarity. \\

Degree distribution\newline
(\texttt{gwdegree(0.50, fixed=TRUE)}) &
\ergmdegreepic &
H6 &
Geometrically weighted degree distribution; positive coefficients favor a more even distribution of ties (fixed decay = 0.50). \\

\bottomrule
\end{tabularx}
\end{table}

\subsection{Separate-network ERGMs and heterogeneity}
\label{sec:separate-ergms}
To assess variation among individual networks, we estimated a separate ERGM for each of the 30 collaboration networks. These models included the baseline \texttt{edges} term and five dyad-independent terms for prior collaboration, expertise, expertise disparity, status, and status disparity (Table~\ref{tab:ergm-terms}). We also estimated a sequence of nested specifications to examine changes in coefficients as these terms were introduced. The corresponding specifications and estimates are reported in Additional file 1. The degree-distribution hypothesis (H6) was evaluated using the block-diagonal models.

Within each setting, we conducted a random-effects meta-analysis for each of the five substantive terms, using coefficient estimates from the ten separately fitted ERGMs. The meta-analyses were estimated using restricted maximum likelihood, with a Knapp--Hartung adjustment to standard errors given the limited number of networks per setting ($k=10$) \cite{hartung2001tests,knapp2003improved}. For each term, we report the summary odds ratio, its confidence interval and statistical significance, the estimated between-network standard deviation ($\hat{\tau}$), $I^2$, and a 95\% prediction interval for the odds ratio in a new network from the same setting. Prediction intervals were calculated using a $t$ distribution with $k-1$ degrees of freedom \cite{riley2011interpretation}.

\subsection{Model estimation and assessment}
\label{sec:model-assessment}

We conducted the analyses in \textit{R} (version 4.5.3), using the \texttt{ergm} package (version 4.12.0) from the \texttt{statnet} suite and the \texttt{network} package (version 1.20.0) for network representation. The pooled models additionally accounted for the distribution of collaboration ties across actors and were estimated using Markov Chain Monte Carlo maximum likelihood (MCMC-MLE). Random-effects meta-analyses were conducted using the \texttt{metafor} package (version 5.2-1) \cite{viechtbauer2010conducting}.

The pooled models were initialized with estimates from the corresponding dyad-independent specifications, with the degree-distribution coefficient set to zero. For the final setting-specific models of software co-contribution and scientific coauthorship, we used a maximum of 60 MCMLE iterations, an MCMC burn-in of 1,000,000 iterations, an initial sampling interval of 65,536, an effective-size target of 128, and a final boost of 8.

We assessed MCMC convergence and evaluated goodness of fit (GoF) by comparing observed network characteristics with simulations from the fitted models. MCMC behavior was examined using \texttt{mcmc.diagnostics()}. Simulation-based goodness-of-fit diagnostics for the combined 30-network model are reported in Additional file 5.

For the three setting-specific pooled models, we generated 500 constrained simulations per model, using an MCMC burn-in of 1,000,000 iterations and an interval of 65,536. These assessments compared observed and simulated values of the statistics included in each model (Additional file 7). For the separate-network models, we generated 100 simulated networks per model and examined modeled statistics, degree, edgewise-shared-partner, and geodesic-distance distributions (Additional files 2--4).



\section{Results}
\label{sec:results}
\subsection{ERGM results}

\begin{table}[htbp]
\centering
\small
\caption{Combined block-diagonal ERGM estimates across 30 collaboration networks.}
\label{tab:crossdomain-block-m5d}
\setlength{\tabcolsep}{4pt}
\renewcommand{\arraystretch}{1.15}
\begin{tabularx}{\textwidth}{@{}>{\raggedright\arraybackslash}Xcrrrcr@{}}
\toprule
\textbf{Construct} & \textbf{Hyp.} & $\hat{\theta}$ & \textbf{SE} & \textbf{OR} & \textbf{95\% CI for OR} & $p$ \\
\midrule
Baseline tie prevalence & --- & $-3.644$ & $0.009$ & $0.026$ & $[0.026, 0.027]$ & $<.001$ \\
Prior collaboration     & H1  & $3.953$  & $0.012$ & $52.10$ & $[50.90, 53.33]$ & $<.001$ \\
Expertise               & H2  & $-0.183$ & $0.004$ & $0.833$ & $[0.826, 0.840]$ & $<.001$ \\
Expertise disparity     & H3  & $-0.217$ & $0.007$ & $0.805$ & $[0.794, 0.815]$ & $<.001$ \\
Status                  & H4  & $0.053$  & $0.004$ & $1.054$ & $[1.047, 1.062]$ & $<.001$ \\
Status disparity        & H5  & $-0.118$ & $0.006$ & $0.889$ & $[0.879, 0.898]$ & $<.001$ \\
Degree distribution     & H6  & $-0.916$ & $0.034$ & ---     & ---              & $<.001$ \\
\bottomrule
\end{tabularx}

\vspace{3pt}
\begin{minipage}{\textwidth}
\footnotesize
\textit{Note.} Coefficients are conditional on the other model terms. Expertise- and status-level terms use the sum of both actors' attributes; disparity terms use their absolute difference. Odds ratios and their confidence intervals are exponentiated coefficients. The degree-distribution statistic has a fixed decay of 0.50 and no constant dyadic odds-ratio interpretation. Log-likelihood: -198,917.3; AIC: 397,848.7; BIC: 397,935.4.
\end{minipage}
\end{table}

\subsubsection{Prior collaboration (H1)}

Tables~\ref{tab:crossdomain-block-m5d} and~\ref{tab:setting-block-m5d} present the estimates from the 30-network pooled block-diagonal ERGM and the three setting-specific pooled block-diagonal ERGMs, respectively. Prior collaboration showed the most consistent association with focal-period collaboration. In the 30-network model, pairs with a prior collaboration tie had substantially higher odds of collaborating than pairs without such a tie ($OR=52.10$, 95\% CI $[50.90, 53.33]$, $p<.001$). This association was also positive in all three setting-specific models and all 30 separate-network models. It recurred even in scientific coauthorship networks, where prior ties represented only 1.0\% of eligible pairs, compared with approximately 11\% in classroom and software networks. These findings support H1 and identify relational history as a recurring feature of collaboration across organizational settings.

\subsubsection{Expertise and expertise disparity (H2--H3)}

In the 30-network model, higher combined expertise was associated with lower odds of collaboration among pairs with the same difference in expertise ($OR=0.833$, $p<.001$), contrary to H2. This negative association was also observed in the setting-specific classroom ($\hat{\theta}=-0.084$, $p<.05$) and scientific ($\hat{\theta}=-0.336$, $p<.001$) models. However, expertise level was not statistically significant in the software model ($\hat{\theta}=0.006$).

Expertise disparity was also negatively associated with collaboration in the 30-network model ($OR=0.805$, $p<.001$). Among pairs with the same combined expertise, greater differences between collaborators were associated with lower odds of collaboration, indicating a tendency toward expertise similarity rather than the disparity predicted by H3. This association was also negative in the setting-specific software ($\hat{\theta}=-0.152$, $p<.001$) and scientific ($\hat{\theta}=-0.051$, $p<.001$) models but was not statistically significant in the classroom model ($\hat{\theta}=-0.016$, $p=.711$). The separate-network estimates showed additional variation in these associations (Additional file~1).

\subsubsection{Status and status disparity (H4--H5)}

In the 30-network model, higher combined status was positively associated with collaboration among pairs with the same difference in status ($OR=1.054$, $p<.001$), supporting H4. This positive association was also observed in the setting-specific software ($\hat{\theta}=0.031$, $p<.001$) and scientific ($\hat{\theta}=0.110$, $p<.001$) models. However, status was not statistically significant in the classroom model ($\hat{\theta}=0.040$).

Status disparity was negatively associated with collaboration in the 30-network model ($OR=0.889$, $p<.001$). Among pairs with the same combined status, greater differences between collaborators were associated with lower odds of collaboration, indicating a tendency toward status similarity rather than the disparity predicted by H5. This association was also negative in the setting-specific software ($\hat{\theta}=-0.145$, $p<.001$) and scientific ($\hat{\theta}=-0.235$, $p<.001$) models but was not statistically significant in the classroom model ($\hat{\theta}=-0.045$). The separate-network estimates showed negative status-disparity coefficients in nine of the ten software networks and nine of the ten scientific networks (Additional file~1).

\subsubsection{Distribution of collaboration ties (H6)}

In the 30-network model, the negative degree-distribution coefficient ($\hat{\theta}=-0.916$, $SE=0.034$, $p<.001$) favored a more concentrated distribution of collaboration ties, contrary to H6. Nevertheless, the setting-specific models showed a different pattern: positive coefficients in classroom ($\hat{\theta}=6.101$, $p<.001$) and software ($\hat{\theta}=0.819$, $p<.001$) models favored a more even distribution of ties, whereas the negative coefficient in the scientific model ($\hat{\theta}=-1.263$, $p<.001$) favored greater concentration. Thus, the results supported H6 in the classroom and software models, but not in the scientific or 30-network models.

\begin{table}[htbp]
\centering
\small
\caption{Setting-specific block-diagonal ERGM estimates, pooling ten networks within each organizational setting.}
\label{tab:setting-block-m5d}
\setlength{\tabcolsep}{5pt}
\renewcommand{\arraystretch}{1.25}
\begin{tabularx}{\textwidth}{@{}>{\raggedright\arraybackslash}Xccc@{}}
\toprule
\textbf{Construct} & \textbf{Classroom} & \textbf{Software} & \textbf{Scientific} \\
\midrule
Baseline tie prevalence   & $-3.853^{***}$ ($0.115$) & $-5.406^{***}$ ($0.038$) & $-3.537^{***}$ ($0.013$) \\
Prior collaboration       & $1.700^{***}$ ($0.078$) & $4.851^{***}$ ($0.036$)  & $7.223^{***}$ ($0.043$) \\
Expertise                 & $-0.084^{*}$ ($0.037$) & $0.006$ ($0.008$) & $-0.336^{***}$ ($0.008$) \\
Expertise disparity & $-0.016$ ($0.043$) & $-0.152^{***}$ ($0.012$) & $-0.051^{***}$ ($0.010$) \\
Status                    & $0.040$ ($0.039$) & $0.031^{***}$ ($0.007$) & $0.110^{***}$ ($0.005$) \\
Status disparity    & $-0.045$ ($0.045$) & $-0.145^{***}$ ($0.012$) & $-0.235^{***}$ ($0.008$) \\
Degree distribution       & $6.101^{***}$ ($0.654$) & $0.819^{***}$ ($0.080$) & $-1.263^{***}$ ($0.048$) \\ \midrule
Log-likelihood & $-3{,}568.8$ & $-39{,}950.9$ & $-141{,}416.2$ \\
AIC            & $7{,}151.5$ & $79{,}915.8$ & $282{,}846.4$ \\
BIC            & $7{,}205.4$ & $79{,}992.8$ & $282{,}931.1$ \\
\bottomrule
\end{tabularx}
\vspace{3pt}
\begin{minipage}{\textwidth}
\footnotesize
\textit{Note.} Cells report coefficient estimates $\hat{\theta}$ (standard errors). All models contain the seven statistics in Table~\ref{tab:ergm-terms}; only within-network dyads are eligible. $^{*}p<.05$, $^{***}p<.001$. The degree-distribution statistic uses a fixed decay of 0.50. 
\end{minipage}
\end{table}

\subsection{Between-network heterogeneity}
\label{sec:results-variation}

The random-effects meta-analyses showed positive associations between prior collaboration and focal-period collaboration in all three settings (Table~\ref{tab:meta}). The summary odds ratios were $5.59$ (95\% CI $[3.17, 9.86]$) for classroom teams, $166.3$ ($[56.4, 490.8]$) for software co-contribution, and $293.2$ ($[96.2, 893.6]$) for scientific coauthorship (all $p<.001$). However, the magnitude of these associations varied substantially among networks ($I^2=89.2\%$, $99.2\%$, and $98.4\%$, respectively). Despite this variation, the prediction intervals for software and scientific networks remained above an odds ratio of 1, whereas the classroom prediction interval included 1.

The summary association for expertise level was negative in classroom ($OR=0.93$, $p=.022$) and scientific networks ($OR=0.77$, $p=.003$). Status disparity also showed a negative summary association in software networks ($OR=0.78$, $p=.001$). None of the remaining expertise- or status-related summary associations were statistically significant. Moreover, all prediction intervals for these characteristics included an odds ratio of 1, even when the summary association was significant. 

Therefore, these findings suggest that prior collaboration was more consistently associated with collaboration across individual networks, whereas the associations involving expertise and status were less consistent. Detailed separate-network coefficient estimates are provided in Additional file 1, and the corresponding goodness-of-fit diagnostics are provided in Additional files 2--4.

\begin{table}[!htbp]
\centering
\caption{Random-effects meta-analyses of separate-network coefficients within each organizational setting.}
\label{tab:meta}
\scriptsize
\setlength{\tabcolsep}{2pt}
\renewcommand{\arraystretch}{1.12}
\begin{tabularx}{\textwidth}{@{}l>{\raggedright\arraybackslash}Xcccccc@{}}
\toprule
\textbf{Setting} & \textbf{Construct} & \textbf{OR} & \textbf{95\% CI} & $p$ & $\hat{\tau}$ & $I^2$ & \textbf{95\% PI for OR} \\
\midrule
\multirow{5}{*}{\shortstack[l]{Classroom\\project-team}}
 & Prior collaboration       & 5.59 & [3.17, 9.86] & $<.001$ & 0.74 & 89.2 & [0.96, 32.72] \\
 & Expertise                 & 0.93 & [0.87, 0.99] & $.022$  & 0.04 & 18.6 & [0.83, 1.04] \\
 & Expertise disparity & 0.97 & [0.87, 1.09] & $.556$  & 0.09 & 30.7 & [0.77, 1.22] \\
 & Status                    & 1.04 & [0.97, 1.11] & $.272$  & 0.03 & 9.5  & [0.94, 1.14] \\
 & Status disparity    & 0.95 & [0.87, 1.03] & $.200$  & 0.00 & 0.0  & [0.87, 1.03] \\
\midrule
\multirow{5}{*}{\shortstack[l]{Software\\co-contribution}}
 & Prior collaboration       & 166.3 & [56.4, 490.8] & $<.001$ & 1.47 & 99.2 & [5.06, 5,465.7] \\
 & Expertise                 & 0.94  & [0.71, 1.25]  & $.645$  & 0.39 & 99.4 & [0.37, 2.38] \\
 & Expertise disparity & 0.87  & [0.61, 1.25]  & $.416$  & 0.50 & 99.1 & [0.27, 2.85] \\
 & Status                    & 1.01  & [0.92, 1.11]  & $.794$  & 0.13 & 95.0 & [0.75, 1.37] \\
 & Status disparity    & 0.78  & [0.69, 0.89]  & $.001$  & 0.16 & 92.3 & [0.54, 1.14] \\
\midrule
\multirow{5}{*}{\shortstack[l]{Scientific\\coauthorship}}
 & Prior collaboration       & 293.2 & [96.2, 893.6] & $<.001$ & 1.53 & 98.4 & [7.71, 11,147.6] \\
 & Expertise                 & 0.77  & [0.67, 0.89]  & $.003$  & 0.20 & 97.7 & [0.48, 1.24] \\
 & Expertise disparity & 0.99  & [0.86, 1.13]  & $.823$  & 0.18 & 95.3 & [0.64, 1.52] \\
 & Status                    & 1.07  & [0.98, 1.16]  & $.110$  & 0.11 & 97.2 & [0.83, 1.37] \\
 & Status disparity    & 0.79  & [0.61, 1.01]  & $.059$  & 0.34 & 99.2 & [0.35, 1.76] \\
\bottomrule
\end{tabularx}
\vspace{3pt}
\begin{minipage}{\textwidth}
\footnotesize
\textit{Note.} Random-effects models were estimated by restricted maximum likelihood with Knapp--Hartung adjustment; $k=10$ networks per setting. Expertise and status refer to level associations, and disparity refers to associations with absolute differences. $\hat{\tau}$ is the between-network standard deviation on the log-odds scale; $I^2$ is reported as a percentage. PI is the 95\% prediction interval for the odds ratio in a new network from the same setting. These models omit the degree-distribution statistic. Status is measured by prior leadership experience in classroom networks, follower count in software networks, and \textit{h}-index in scientific networks.
\end{minipage}
\end{table}

\section{Discussion}

This study examined how relational history, individual characteristics, and network structure are associated with team formation across 30 networks in three organizational settings. Guided by the multitheoretical multilevel (MTML) framework~\cite{contractor2006testing}, we considered these explanations jointly and compared their associations across classroom teams, software co-contribution networks, and scientific journals. Our findings reveal an important distinction in team formation: prior collaboration was positively associated with observed ties in all 30 networks, whereas associations with expertise, status, and similarity, as well as degree-distribution patterns, varied across settings. This comparison provides insights into which explanations of team formation recur across different forms of collaborative work.

\subsection{Relational history as a recurring mechanism of team formation}

Prior collaboration showed the most consistent association with team formation across the 30 networks (RQ1). Previous studies have demonstrated the importance of established relationships for teammate selection~\cite{hinds2000choosing}, participation in software projects~\cite{HahnMoonZhang2008}, and scientific collaboration~\cite{ramasco2004self,lerner2025relational}. Our findings extend this evidence by showing that prior relationships remain positively associated with team formation across organizational settings with different forms of participation, membership boundaries, and opportunities to work together. Even in scientific networks, where prior coauthorship represented a relatively small proportion of eligible pairs, established relationships remained strongly associated with subsequent coauthorship.

The consistency of this finding is especially important when considering the other mechanisms examined in this study. Previous working relationships can build trust and provide information about others' capabilities, reliability, and working practices, increasing familiarity and reducing uncertainty when forming subsequent collaborations~\cite{hinds2000choosing}. Lungeanu et al.~\cite{lungeanu2014understanding} similarly connected repeated scientific collaboration to transactive memory and team learning. These relational advantages may help explain why prior collaboration remains relevant across settings, even when the characteristics associated with team formation differ.

Prior relationships may also provide social incentives and access to collaborative opportunities. Established collaborators can maintain connections through shared projects and communities, creating opportunities to work together again~\cite{HahnMoonZhang2008,GomezZara2019}. From a social capital perspective, these relationships can facilitate coordination while also reinforcing existing collaboration networks \cite{uzzi2018social}. Although the magnitude of the association varied across networks, its consistently positive direction suggests that relational history is a recurring feature of team formation across organizational settings. This finding strengthens the argument that understanding team formation requires examining existing social relationships alongside the individual characteristics of potential collaborators.

\subsection{Expertise and status play different roles in team formation}

Although expertise (RQ2) and status (RQ3) can both make individuals attractive collaborators, our findings suggest that they are associated with team formation in different ways. Higher expertise was negatively associated with collaboration in the 30-network ERGM and in the classroom and scientific setting-specific models, whereas the software model showed no significant association. In contrast, higher status was positively associated with collaboration in the 30-network ERGM and the software and scientific setting-specific models. These patterns challenge the assumption that experience and professional recognition necessarily correspond to similar opportunities for collaboration.

One important distinction is between possessing relevant capabilities and being recognized within a community. Expertise can contribute to the execution of collaborative work, but its value may depend on the knowledge required for a particular project. Experienced individuals may also face competing commitments that limit their participation in additional collaborations. Status, by contrast, may provide visibility and access to resources and professional networks~\cite{piazza2014status,rua2023reaching}. These interpretations are consistent with research on scientific collaboration and partner selection~\cite{bozeman2004scientists,birnholtz2007researchers}, although we do not directly measure these processes.

The differences across settings also point to the importance of how these characteristics are expressed. In software and scientific communities, GitHub followers and scholarly recognition may provide visibility within broader professional networks, whereas classroom teams form within bounded course populations. These distinctions may help explain why status was associated with team formation in software and scientific networks but not in classrooms. They also caution against treating expertise and status as interchangeable across settings, where the measures represent different forms of experience and recognition. This interpretation reinforces the MTML perspective that individual characteristics should be considered alongside relational and organizational factors in team formation.

\subsection{Similarity and complementarity in collaborator selection}

Contrary to our predictions about expertise and status disparity, the software and scientific ERGMs generally favored ties between individuals with similar levels of these characteristics, while the classroom patterns were less clear. This finding raises an important distinction between assembling a team and realizing the benefits of complementary membership. Individuals with different experience or status levels may offer access to knowledge, guidance, and resources, but these differences can also introduce coordination challenges or discourage partnerships~\cite{plonka2015knowledge,castellucci2010s,zhelyazkov2021marriage,bhattacharya2014partnership}. Thus, the potential advantages of complementarity do not necessarily make relationships between individuals with different characteristics more likely to form.

Importantly, our measures capture differences in expertise levels rather than variety in the kinds of expertise individuals possess. Two similarly experienced individuals may contribute complementary technical knowledge, while individuals with different levels of experience may possess overlapping skills. Consequently, the observed tendency toward expertise similarity does not imply that teams lack complementary capabilities or that expertise variety is undesirable. Instead, these findings highlight a distinction between the characteristics associated with team formation and those that may contribute to subsequent team performance.

\subsection{How organizational settings shape collaboration structures}

The degree-distribution results provide a different perspective on how organizational settings shape team formation (RQ4). The classroom and software ERGMs favored a more even distribution of collaboration ties, whereas the scientific ERGM favored greater concentration. This contrast challenges the expectation that limits on individuals' time and coordination capacity necessarily produce similar structural patterns across settings~\cite{cummings2005collaborative,lee2026activity}. Although these constraints may influence the number of relationships individuals maintain, the observed distribution of ties also depends on how collaborative work is organized.

For instance, a multi-authored publication can generate several coauthorship ties within a single project, while classroom teams and software repositories involve different forms of participation. Consequently, network degree may reflect the size and organization of collaborative activities rather than individual capacity alone. These differences reinforce the importance of considering organizational arrangements when interpreting structural explanations of team formation within the MTML framework~\cite{contractor2006testing}.

\subsection{Theoretical and practical implications}

Our study contributes to the MTML perspective by comparing relational, individual, and structural explanations of team formation within a common modeling framework across three organizational settings. By examining multiple networks per setting, we show that these explanations do not recur to the same extent. Prior collaboration was consistently associated with observed ties, whereas expertise, status, similarity, and degree distribution varied more across settings. This comparison extends existing research by distinguishing a recurring role for relational history from associations that appear more sensitive to organizational context. Established relationships may provide familiarity, trust, and access to working arrangements, while the relevance of individual characteristics may depend more on particular tasks and opportunities for collaboration.

For organizational policies and work practices, the consistency of prior collaboration highlights a tension between maintaining established relationships and broadening participation. Familiarity and trust can facilitate continued collaboration~\cite{huckman2009team,mcallister1995affect}, but reliance on established social networks may also reinforce inequalities in access to collaborative opportunities~\cite{ibarra1992homophily}. Research shows that organizational structures shape opportunities for interaction~\cite{kleinbaum2013discretion}, while assigning individuals to shared projects can foster new relationships across organizational boundaries~\cite{yakubovich2019friendship}. Organizations could therefore create structured opportunities for newcomers to work with established members and participate in projects beyond their existing networks. Such practices may broaden participation while preserving the benefits of established relationships.

The varying associations with expertise and status also suggest that team organizers should consider the contributions required for particular projects rather than relying primarily on individuals' experience or recognition. When team variety is an objective, identifying complementary skills and creating opportunities for participation may be more informative than differences in overall expertise or status levels. Social recommendation systems could support these practices by making relevant skills visible and helping individuals discover unfamiliar collaborators~\cite{twyman2022teammate,alkan2018opportunity,gomez2020taxonomy}. Whether these practices foster more inclusive and effective teams remains an important question for future research.

\subsection{Limitations and future work}

Several limitations qualify these interpretations. First, the observed ties do not reveal the decisions or processes through which collaborations were formed~\cite{KatzMartin1997,KalliamvakouEtAl2016}. MyDreamTeam records teams assembled through participant invitations, whereas contributions to shared repositories and scientific coauthorship do not necessarily involve explicit partner selection. As a result, we cannot determine with the current data whether the observed associations reflect preferences for particular collaborators, access to projects, or other opportunities for participation. These ties also do not measure the quality of the collaborations. Future experimental studies could examine how these factors influence collaboration choices.

Second, individuals' expertise and status were measured using domain-specific indicators: self-reported skills and prior leadership experience in the student setting, repository activity and follower counts in the software setting, and prior publications and $h$-index in the scientific setting. Standardization within networks does not make these measures equivalent. The follower-count and $h$-index snapshots also did not strictly precede the focal period, and missing $h$-index values were coded as zero. Consequently, differences in the estimated associations cannot be attributed solely to organizational setting.

Third, the analyzed networks represent selected samples rather than all potential collaborators in each domain. The established activity thresholds restricted the software and scientific networks to include more active participants, and we excluded individuals without a focal-period tie. Because this exclusion depends on the outcome being modeled, it can affect network density and estimated covariate associations. The resulting estimates apply to the selected network populations, not to all people who might have joined those collaborations. Some individuals may also appear in more than one software or journal network, whereas the meta-analyses assume independent network estimates. In software networks, node eligibility also partly relied on cumulative repository activity recorded after the focal period, thereby introducing an additional retrospective selection constraint.

Fourth, the ERGM specifications were constrained by convergence difficulties. Models including geometrically weighted edgewise shared-partner (\texttt{GWESP}) and geometrically weighted dyadwise shared-partner (\texttt{GWDSP}) terms did not converge reliably across all three settings. Although the software ERGMs with \texttt{GWESP} converged (Additional file 1, Table S6), comparable models did not converge reliably for the classroom and scientific networks. The final pooled ERGMs therefore include a geometrically weighted degree term but do not account for shared-partner dependence. Consequently, we cannot determine how including these additional structural dependencies would affect the estimated associations.

Lastly, the pooled ERGMs impose common coefficients across their constituent networks, and differences in unexplained variation may affect their comparability~\cite{duxburyWertsching2023}.

Future research should examine larger samples of comparable networks, retain peripheral participants, and use measures collected before tie formation. Linking observed ties to invitations, project opportunities, and task assignments would help distinguish who is available from whom people prefer to work with. Such data could also test whether familiarity, trust, unequal access to collaborators, or incentives for complementary contributions help explain the variation documented in the present study.

\section{Conclusion}
Guided by the MTML framework, this study compared relational, individual, and structural explanations of team formation across 30 networks from classroom project teams, open-source software development, and scientific coauthorship. Prior collaboration was positively associated with observed ties across all networks, although the magnitude of this association varied. In contrast, expertise, status, and differences in these characteristics showed less consistent associations, while degree-distribution patterns differed across settings. By examining multiple networks within each setting, this study distinguishes the recurring role of relational history from the more context-dependent associations of individual characteristics and network structure in team formation.

\section{Declarations}

\subsection*{Ethics approval and consent to participate}
The MyDreamTeam component consisted of a secondary analysis of de-identified student-team data originally collected under a Northwestern University Institutional Review Board protocol. The present study involved no new recruitment, intervention, or direct interaction with participants. Access to and use of the de-identified data were governed by the applicable data-use agreement and institutional requirements. Consent procedures for the original data collection were addressed under the original approved protocol. The GHTorrent/GitHub and SciSciNet components used publicly available archival data and involved no direct interaction with human participants.

\subsection*{Consent for publication}
Not applicable.

\subsection*{Availability of data and materials}
The GHTorrent/GitHub source data used to construct the open-source collaboration networks were obtained from the March 6, 2021 GHTorrent data dump \cite{Gousios2013}. SciSciNet data are openly available from the SciSciNet Figshare collection at \url{https://doi.org/10.6084/m9.figshare.c.6076908.v1} \cite{lin2023}. The MyDreamTeam source data are not publicly available because they contain restricted student records; access to any shareable de-identified derivative data is subject to approval by the data owner and to applicable ethics and data-use requirements. The Python and R code used to construct the collaboration networks and estimate the ERGMs is available at \url{https://github.com/RINGZ-Lab/cross-context-collaboration-ergm} and is archived as release v1.0.0 at Zenodo: \url{https://doi.org/10.5281/zenodo.23275574}. The repository contains the instructions and dependency information required to reproduce the analyses, and the code is released under the MIT License. 

\subsection*{Use of Generative AI}
During the preparation of this manuscript, the authors used OpenAI's ChatGPT to assist with language editing, improve the clarity and organization of the text, and provide feedback on the presentation of the literature and findings. All AI-generated suggestions were critically reviewed and selectively incorporated by the authors, who retain full responsibility for the analyses, interpretations, and final manuscript.

\subsection*{Competing interests}
The authors declare that they have no competing interests.

\subsection*{Funding}
This work was supported by the U.S. National Science Foundation under awards SBE-2341431 and SBE-2341432.

\subsection*{Authors' contributions}
AX: conceptualization, methodology, software, formal analysis, visualization, and writing---original draft preparation. JX: methodology; resources and data curation, including substantive guidance on data definitions; validation through review of the data-processing and analysis code; and writing---review and editing. NC: conceptualization. DG-Z: conceptualization, methodology, supervision, project administration, and writing---review and editing. All authors contributed to the interpretation of the results and approved the final manuscript.

\subsection*{Acknowledgements}
Not applicable.

\section*{Supplementary Information}

\noindent\textbf{Additional File 1.} Supplementary tables (Tables S1--S9): network characteristics, complete dyad-independent reference ERGM estimates and GHTorrent estimates, estimation status, and raw covariate and prior-tie distributions.

\noindent\textbf{Additional File 2.} Goodness-of-fit diagnostics for the classroom project-team ERGM models.

\noindent\textbf{Additional File 3.} Goodness-of-fit diagnostics for the software co-contribution ERGM models.

\noindent\textbf{Additional File 4.} Goodness-of-fit diagnostics for the scientific co-authorship ERGM models.

\noindent\textbf{Additional File 5.} Goodness-of-fit diagnostics for the Cross-Domain 30-Block ERGM.

\noindent\textbf{Additional File 6.} Empirical Distributions Supporting Contributor-Selection Thresholds.

\noindent\textbf{Additional File 7.} Goodness-of-fit diagnostics for the three setting-specific pooled block-diagonal (GWdegree) ERGMs.
\backmatter
\bibliography{sn-bibliography}


\end{document}